\documentclass[aps,prd,amsmath,amssymb]{revtex4-2}
\usepackage{epsfig,xcolor,amsmath,tikz}
\usepackage{graphicx}
\usepackage{epsfig}
\usepackage{color}
\usepackage{physics}
 \begin{document}
\title{Generalized Unimodular Gravity}
\author{J\'ulio C. Fabris}
\email[]{julio.fabris@cosmo-ufes.org}
\affiliation{N\'ucleo Cosmo-ufes \& Departamento de F\'isica, Universidade Federal do Esp\'irito Santo,
Avenida Fernando Ferrari, 514, Goiabeiras, 29060-900, Vit\'oria, Espir\'ito Santo, Brazil }
\author{Alexander Yu. Kamenshchik}
\email[]{kamenshchik@bo.infn.it}
\affiliation{Department of Physics and Astronomy ``A. Righi'', University of Bologna, via Irnerio 46,  40126 Bologna, Italy\\
INFN, section of Bologna, viale Berti Pichat 6/2, 40127 Bologna, Italy}

\begin{abstract}

The Unimodular Gravity is an alternative to General Relativity which gives a new approach to the cosmological constant problem. It can be generalized by extending the relation for the lapse function allowing to consider other matter components (including dark matter) given to them a geometrical formulation. We present the main features of the Generalized Unimodular Gravity discussing the implications both for the background and the perturbed universe in a single component framework. It is shown that, at both level, the results of the geometric approach coincide with the usual matter formulation of General Relativity.
\end{abstract}

\maketitle
\vspace*{6pt}

\noindent

\label{sec:intro}
\section{Introduction}

The standard cosmological model fits with extraordinary precision and simplicity the cosmological observational data available presently. However, this impressive success is achieved with an uncomfortable addition of two components which form the dark sector of the cosmic matter and energy budget. Dark matter is introduced in order to explain the observed anomalies in the dynamics of the virialized systems like galaxies and clusters of galaxies; dark energy, on the other hand, is introduced to explain the stage of accelerated expansion of the universe which characterizes the recent cosmic evolution. Both dark matter and dark energy are responsible for 95\% of the matter-energy of the universe. The observational evidences for the existence of these two components are
very strong and appear at the different types of observation. However, we may dubbed of {\it uncomfortable} the introduction of these dark sector since no direct detection of any of their components has been obtained until now in spite of many efforts. In the case of the dark energy, it can be explained in a very simple and appealing way by considering it as the quantum vacuum energy, which exhibits a negative pressure necessary to drive the accelerated expansion. However, such nice identification is spoiled by a huge discrepancy between the estimations of the energy of quantum vacuum coming from quantum field theory, and the observed value inferred from the accelerated expansion. In the case of dark matter, many particle candidates appear from extensions of the standard model of elementary particle, but none of them has appeared either in the particle accelerators like the LHC neither in the experiments conceived to detected them from cosmic events.

In what concerns the dark energy component, interpreted as the energy of the quantum vacuum, one possibility for circumventing the huge discrepancy of the theoretical predictions and the observational results is to impose a degravitating mechanism: the vacuum energy is there, but gravity is, contrarily to all other matter/energy components, does not feel it. This seems to be a serious deviation from one of the cornerstone of the General Relativity (GR) theory, that is, all kind of matter and energy creates gravitational effects. However, the vacuum energy obeys, in view of the Lorentz invariance, a very peculiar equation of state, $p = - \rho$, and this equation of state allows to mimic its effect through a cosmological constant $\Lambda$, which is a pure geometric term. Moreover, the equation of state of the vacuum energy leads to a de Sitter space-time, which is a maximally symmetric space with many peculiar properties. We may argue that all these considerations single out the energy of quantum vacuum among all other matter/energy contributions.

One variant of GR that leads to the degravitation of the vacuum energy is the Unimodular Gravity (UG) \cite{uni}.
Unimodular gravity is one of the oldest alternatives to General Relativity (1919). Its structure is similar to that of GR, with an extra condition:
\begin{eqnarray}
\sqrt{-g} = 1.
\end{eqnarray}
This extra condition has two immediate consequences: it breaks the general diffeomorphism invariance, another cornerstone of GR, leading to the transverse diffeomorphism (TDiff); it leads to a set of traceless equations for the gravitational field.
This condition can be extended, allowing to use any coordinate system, by introducing an external tensorial density $\xi$ such that,
\begin{eqnarray}
\sqrt{-g} = \xi.
\end{eqnarray}

Presently, the Unimodular Gravity (UG) has been revived in view of the cosmological constant problem \cite{wei,martin,uni}. In what follows, it , will be presented an extension of the unimodular condition obtained by fixing the lapse function as a function of the determinant of the spatial metric. See Ref. \cite{BK} for a detailed description of this proposal. This extension, dubbed
{\it Generalized Unimodular Gravity} (GUG), allows to reproduce geometrically the effects of the a matter component, at least in some specific context, for example, for barotropic fluids. The analysis of the implications of GUG at background and perturbative cosmological framework is the main object of this paper. The analysis presented here follows closely Ref. \cite{FK}

In next section, the traditional UG is briefly revised. In section 3, the Generalized Unimodular Gravity is presented, and the cosmological implications for a flat universe is discussed in section 4 and 5. A perturbative analysis is performed in section 6, and the section 7 contains our main conclusions. Our convention are the following: the signature is $(+---)$, the latin indices runs for the four coordinates ($i,j,... = 0, 1, 2, 3$) while the greek indices cover the spatial coordiinates ($\alpha, \beta, ... = 1, 2, 3$).

\section{Unimodular Gravity}

The unimodular condition can be implemented by imposing a suitable constraint in the Einstein-Hilbert Lagrangian. Consider the action:
\begin{eqnarray}
\label{action1}
{\cal S} = \int d^4x\biggr\{\sqrt{-g}R - \chi(\sqrt{-g} - \xi)\biggl\} + \int d^4 x \sqrt{-g}{\cal L}_m.
\end{eqnarray}
In this expression, $\xi$ is tensorial density which can be viewed as an external field (not subjected to the variational principle). If $\xi = 1$ the original unimodular condition is recovered.

From the action (\ref{action1}) the following field equations can be obtained:
\begin{eqnarray}
\label{erg1}
R_{\mu\nu} - \frac{1}{2}g_{\mu\nu}R + \frac{\chi}{2}g_{\mu\nu} = 8\pi GT_{\mu\nu},
\end{eqnarray}
supplemented by the constraint,
\begin{eqnarray}
\label{vin-rg-1}
\xi = \sqrt{-g}.
\end{eqnarray}

Introducing the constraint into the field equations, we obtain the equations for unimodular gravity:
\begin{eqnarray}
\label{erg2}
R_{\mu\nu} - \frac{1}{4}g_{\mu\nu}R = 8\pi G\biggr(T_{\mu\nu} - \frac{1}{4}g_{\mu\nu}T\biggl).
\end{eqnarray}
The conservation laws now take the form:
\begin{eqnarray}
\label{brg1}
\frac{R^{;\nu}}{4} = 8\pi G\biggr({T^{\mu\nu}}_{;\mu} - \frac{1}{4}T^{;\nu}\biggl).
\end{eqnarray}

The cosmological constant, interpreted as vacuum energy, is written as:
\begin{eqnarray}
T^\Lambda_{\mu\nu} = \Lambda g_{\mu\nu} \quad T^\Lambda = 4\Lambda.
\end{eqnarray}
Thus,
\begin{eqnarray}
T^\Lambda_{\mu\nu} - \frac{1}{4}g_{\mu\nu}T^\Lambda = 0.
\end{eqnarray}
Vacuum energy does not contribute to the dynamics.

By {\it imposing} the conservation of the energy-momentum tensor,
\begin{eqnarray}
\label{cons-rg-1}
{T^{\mu\nu}}_{;\mu} = 0,
\end{eqnarray}
we obtain
\begin{eqnarray}
\label{erg3}
R_{\mu\nu} - \frac{1}{2}g_{\mu\nu}R = 8\pi GT_{\mu\nu} + g_{\mu\nu}\Lambda.
\end{eqnarray}
The GR equations with a cosmological constant are obtained. 
However, the cosmological constant emerges as an integration constant. 
In a sense, the connection to vacuum energy is lost. 

In unimodular theory, there is no requirement to impose the conservation of the energy-momentum tensor as in GR.
If we allow for an extension of the conservation laws, we find a very different scenario.
Yet, the cosmological constant remains {\it hidden} within the unimodular theory.

\section{The Generalized Unimodular Gravity}

The idea behind the Generalized Unimodular Gravity (GUG) is quite simple:  the lapse function is treated non as a free Lagrange multiplier but as a function of the determinant of the spatial part of the metric. 
Namely, we can fix the condition 
\begin{equation}
N = \frac{1}{\gamma}. 
\label{unimod0}
\end{equation}
This is equivalent to the condition
\begin{equation}
\sqrt{-g} = 1. 
\label{unimod1} 
\end{equation}
In the expressions above,
$N$ is the lapse function, $\gamma$ is the determinant of the three-dimensional spatial metric and $g$ is the determinant of the 
spacetime metric. By imposing a more general functional dependence of  the lapse function in terms of the determinant of the spatial metric implies the suppression of the usual
Hamiltonian constraint where $N$ emerges as a Lagrangian multiplier.

The relaxation of the Hamiltonian constraint generates additional ``matter'' degrees of freedom. As some examples, see Refs. \cite{k1,golo}. This idea was used not only in the gravity theory. 
One of the examples is the Dirac's non-linear electrodynamics \cite{dirac}. As is well known the only constraint in the electrodynamics is the Gauss law 
\begin{equation}
{\rm div} \vec{E} = \rho, 
\label{Dirac}
\end{equation}  
where $\vec{E}$ is an electric field and $\rho$ is the electric charge density.  
Dirac has considered the electrodynamics without this constraint.
It was shown that, discarding this constraint, one acquires an additional degree of freedom which can be identified with the electron.

 Let us consider a four-dimensional metric under the following form:
\begin{equation}
ds^2 = N^2dt^2-\gamma_{\alpha\beta}dx^{\alpha}dx^{\beta}. 
\label{metric}
\end{equation}
The lapse function $N$ will be considered, from now on, not as an independent field variable but as a fixed function of the determinant of the spatial metric:
\begin{equation}
N = N(\gamma). 
\label{N}
\end{equation}
That means that we do not have the $0-0$ component of the field equations.
The super-Hamiltonian constrain is absent and we have 9 equations instead of 10 ones.
The $\alpha-\beta$ component of the Einstein equations is modified as consequence of the relation imposed to the lapse function.

As a result we obtain the following equation:
\begin{equation}
R_{\alpha}^{\beta}-\frac12\delta_{\alpha}^{\beta}R+\frac{2N'\gamma}{N}\delta_{\alpha}^{\beta}\left(R_0^0-\frac12 R\right)=0. 
\label{Einstein}
\end{equation} 
However, the Bianchi identities, which is a pure geometric relation, is still valid. This fact will allow us to circumvent the absence of the $0-0$ component of the usual field equations. Moreover, as we will see below, a geometric matter type term appears as a natural bonus.

\section{Flat Friedmann universe}

From now on, it will be considered the flat Friedmann-Robertson-Walker metric.
\begin{equation}
ds^2 = N^2(t)dt^2 - a^2(t)(dx^2+dy^2+dz^2).
\label{Fried}
\end{equation}
The corresponding Christoffel symbols are  
\begin{equation}
\Gamma_{00}^{0} = \frac{\dot{N}}{N}, \Gamma_{\alpha\beta}^0=\frac{\dot{a}a}{N^2}\delta_{\alpha\beta}, \Gamma_{\alpha 0}^{\beta}=\delta_{\alpha}^{\beta}\frac{\dot{a}}{a}.
\label{Chris}
\end{equation}

The nonvanishing components of the Ricci tensor are 
\begin{eqnarray}
R_{\alpha}^{\beta}=\delta_{\alpha}^{\beta}\left(-\frac{\ddot{a}}{aN^2}-2\frac{\dot{a}^2}{a^2N^2}+\frac{\dot{N}\dot{a}}{N^3a}\right),\\
R_{0}^{0}=-3\frac{\ddot{a}}{aN^2}+3\frac{\dot{N}\dot{a}}{N^3a}.
\end{eqnarray}
The Ricci scalar is 
\begin{equation}
R = -6\frac{\ddot{a}}{aN^2}+6\frac{\dot{N}\dot{a}}{N^3a}-6\frac{\dot{a}^2}{N^2a^2}.
\label{scal}
\end{equation}

Hence, equation (\ref{Einstein}), with the condition (\ref{N}), takes the following form:
\begin{equation}
2\frac{\ddot{a}}{aN^2}+\frac{\dot{a}^2}{a^2N^2}-2\frac{\dot{N}\dot{a}}{N^3a}+6\frac{N'\gamma\dot{a}^2}{a^2N^3}=0.
\label{Fried1}
\end{equation}
Since
\begin{equation}
\dot{N} = N'\dot{\gamma}=6N'\dot{a}a^5,
\label{N1}
\end{equation}
the dynamical equation becomes:
\begin{equation}
2\frac{\ddot{a}}{aN^2}+\frac{\dot{a}^2}{a^2N^2}-\frac{\dot{N}\dot{a}}{N^3a}=0.
\label{Fried2}
\end{equation}

Defining, 
\begin{eqnarray}
{\cal H} = \frac{\dot a}{a},
\end{eqnarray}
it is possible to find a first integral of equation (\ref{Fried2}) under the form,
\begin{eqnarray}
\label{fi}
\frac{{\cal H}^2a^3}{N} = C = \mbox{constant}.
\end{eqnarray}

The usual cosmic time can be formally defined as
\begin{equation}
d\tau = Ndt.
\label{cosmic}
\end{equation}
The Hubble parameter with respect to the cosmic time takes the form:
\begin{equation}
H \equiv \frac{a_{\tau}}{a}=\frac{\cal H}{N},
\label{Hubble}
\end{equation}
The first integral (\ref{Fried2}) can be rewritten as 
\begin{equation}
H^2a^3N = C = \mbox{constant}.
\label{Fried5}
\end{equation}
leading to the usual Friedmann relation,
\begin{equation}
H^2 = \frac{C}{Na^3}.
\label{Fried6}
\end{equation}

If we choose
\begin{equation}
N = \gamma^{\frac{w}{2}} = a^{3\omega},
\label{barotrop}
\end{equation}
with $w$ a constant, 
we obtain the effective Friedmann equation corresponding, in the GR context, to the case of perfect fluid with the equation of state 
\begin{equation}
p = w\varepsilon,
\label{pressure}
\end{equation}
where $p$ is the pressure.

Untill now a Friedmann model with a single "matter"component has been settled out. But, it is possible to define forms of the lapse function reproducing the behavior of more complicated Friedmann models. 
For example, the lapse function
\begin{equation}
N = \frac{1}{1+C_1 a^3} = \frac{1}{1+C_1\sqrt{\gamma}},
\label{mixture}
\end{equation}
describes a Friedmann universe filled with the mixture of dust and cosmological constant. 

\section{Bianchi's identities and the conservation laws}

The Bianchi's identities
 is a pure geometric relation and it is valid in the context developed above
\begin{equation}
\nabla_{i}\left(R_j^i-\frac12\delta_j^iR\right)=0.
\label{BianchiG}
\end{equation}
Fixing $j = 0$, (\ref{BianchiG}) reads,
\begin{equation}
\nabla_{i}\left(R_0^i-\frac12\delta_0^iR\right)=0,
\label{Bianchi}
\end{equation}
which can be rewritten as,
\begin{equation}
\partial_{0}\left(R_0^0-\frac12R\right)=\Gamma_{0\beta}^{\alpha}R_{\alpha}^{\beta}-\Gamma_{0\alpha}^{\alpha}R_0^0.
\label{Bianchi1}
\end{equation}
The Christoffel symbols are
 \begin{equation}
 \Gamma_{0\beta}^{\alpha} = \frac12\gamma^{\alpha\delta}\dot{\gamma}_{\delta\beta},\ \Gamma_{0\alpha}^{\alpha}= 
 \frac12\gamma^{\alpha\delta}\dot{\gamma}_{\delta\alpha}.
 \label{Chris1}
 \end{equation}
 
 It comes out,
 \begin{equation}
 R_{\alpha}^{\beta} =\frac12\delta_{\alpha}^{\beta}R-\frac{2N'\gamma}{N}\delta_{\alpha}^{\beta}\left(R_0^0-\frac12 R\right).
 \label{Einstein1}
 \end{equation}
 Or,
\begin{eqnarray}
&&\partial_{0}\left(R_0^0-\frac12R\right) \\
&&=\gamma^{\alpha\delta}\dot{\gamma}_{\alpha\delta}\left(\frac14R-\frac12R_0^0-
\frac{N'\gamma}{N}\left(R_0^0-\frac12R\right)\right).
\label{Bianchi2}
\end{eqnarray}

Introducing the notation
\begin{equation}
\varepsilon = R_0^0-\frac12R
\label{energy1}
\end{equation}
and using the identity
\begin{equation}
\delta \gamma = \gamma\gamma^{\alpha\beta}\delta\gamma_{\alpha\beta},
\label{iden2}
\end{equation}
we can rewrite the Bianchi identity in the following simple form 
\begin{equation}
\dot{\varepsilon}=-\frac12\varepsilon\frac{\dot{\gamma}}{\gamma}-\dot{\gamma}\varepsilon\frac{N'}{N},
\label{Bianchi3}
\end{equation}
the prime denoting derivative with respect to $\gamma$.

We find that
\begin{equation}
\varepsilon = \frac{C}{\sqrt{\gamma}N}.
\label{energy2}
\end{equation}
The right-hand side can be interpreted as an effective energy density. 
Analogously, the equation of state parameter is
\begin{equation}
w = 2\frac{d\ln N}{d\ln \gamma}.
\label{pressure1}
\end{equation}
With $w$ constant, we find again the expression (\ref{barotrop}) for the $N$. Moreover, in this case, the equation (\ref{Bianchi3}) assumes the usual form of the conservation law of GR:
\begin{eqnarray}
\dot\varepsilon + 3H(1 + w)\varepsilon = 0.
\end{eqnarray}

For an homogeneous and isotropic, flat universe, the only consistent choice for the lapse function $N$ is that given by a power law, which implies the appearance of effective barotropic fluid with the pressure which is proportional to the energy density, i.e. its equation of state parameter $w$ is constant. Some considerations on a more general background have been presented in Ref. \cite{FK}.

\section{Cosmological perturbations}

From the background point view, a universe can be described, in a good approximation, by a succession of phases each one dominated by a unique fluid having a linear relation between energy density and pressure. In the previous section, it has been shown explicitly that each of these fluids may be mimic by the geometric construction given by the GUG. A natural way to distinguish the {\it geometric} fluid form a {\it matter} fluid is to perform a perturbative analysis. In general, different cosmological set ups leading to the same unperturbed cosmological evolution present specific characteristics for the evolution of the perturbations. But, such consideration must be made with some cautious: it is true for a fluid description compared with an equivalent, from the background point of view, canonical self-interacting scalar field, it is not true when the scalar field follows the k-essence structure in absence of a potential \cite{t}. In the case of theories using, in a way or another, the unimodular proposal, new features appear due to the imposition of the unimodular constraint. In particular, there are many discussions about the use of given gauge condition, which may be or not compatible with those constraints. For discussions about these points, see Refs. \cite{brand,velten,rubio}. 
For this reason, we will perform a perturbative analysis of the cosmological models using GUG using the gauge invariant formalism, but making some considerations on the use of a specific gauge.

At linear level, which will be considered here, the perturbations can be split by tensorial, vectorial and scalar modes that evolve independently. The perturbed tensorial modes are sensitive only to the background relations, and for this reason is not a convenient tracer of the differences between a geometric or fluid description of the cosmic evolution. Vectorial modes in general present only decreasing modes, leaving weak observational traces. For this reason, we will concentrated on scalar modes which are directly related to the perturbations of the matter sector. Hence, let us write the metric in the following form, taking into account only the scalar perturbations:
\begin{equation}
ds^2 = a^2[(1+2\phi)d\eta^2+2B_{,i}dx^{\mu}d\eta-((1-2\psi)\delta_{\mu\nu}-2E_{,\mu\nu})dx^{\mu}dx^{\nu}].
\label{g-inv}
\end{equation}
The functions
\begin{equation}
\Phi = \phi-\frac{1}{a}[a(B-E')]'
\label{Phi}
\end{equation}
and 
\begin{equation}
\Psi = \psi+\frac{a'}{a}(B-E')
\label{Psi}
\end{equation}
are gauge-invariant \cite{mukha}.

The gauge-invariant expression for the perturbation of energy density is 
\begin{equation}
\overline{\delta\varepsilon}= \delta\varepsilon -\varepsilon_0'(B-E').
\label{en-inv}
\end{equation}
The gauge-invariant expressions for the components of the velocity are 
\begin{equation}
\overline{\delta u_0}=\delta u_0-[a(B-E']',
\label{vel}
\end{equation}
\begin{equation}
\overline{\delta u_{\mu}}=\delta u_{\mu}-a(B-E')_{,\mu}. 
\label{vel1}
\end{equation}
All these quantities are invariant with respect to arbitrary gauge transformations independently of the chosen gravity theory.

In General Relativity, one can choose the longitudinal (conformal-Newtonian) gauge, requiring 
\begin{equation}
B = 0,\ E =0.
\label{long}
\end{equation}
In this case 
\begin{equation}
\Phi = \phi,\ \Psi = \psi.
\label{long1}
\end{equation}
In fact, we can always choose two functions $\xi^0$ and $\zeta$ to eliminate 
$B$ and $E$. Indeed, if we have nonzero $B$ and $E$, and considering the general diffeomorphism of General Relativity, we can choose 
\begin{equation}
\zeta = -E,\ \xi^0 = B-E'.
\label{long2}
\end{equation}
The Newtonian gauge has no residual freedom, contrarily to what happens in the synchronous gauge for which $\phi = B = 0$, see \cite{mukha,winf}.

Now, we would like to consider the generalized unimodular gravity with the radiation-type condition 
\begin{equation}
N = \gamma^{\frac{1}{6}}.
\label{com}
\end{equation}
What will be shown for this particular case is valid also for a more general condition $N = \gamma^{n}$, but we choose  condition \eqref{com} for two reasons:
firstly, it is interesting from the physical point of view, secondly, the corresponding formulas look simpler.

In the case of the generalized unimodular gravity, we cannot require simultaneously $B= 0$ and $E = 0$, because we already have a fixed gauge condition, which in the radiation-like case implies 
\begin{equation}
\phi = -\psi - \frac{\Delta E}{3}.
\label{uni-gauge}
\end{equation}
However, we still can require $B = 0$. 
We can use the gauge-invariant variables to write down the Einstein equations. 
We shall have the effective pressure and effective energy density, corresponding to the presence of the radiation in our model.   

When the universe is filled with a perfect fluid the spatial components of the energy-momentum tensor are diagonal and from this fact it follows that 
\begin{equation}
\Psi = \Phi.
\label{phi-psi}
\end{equation}
Now, we can write down the following set of the effective Einstein equations:
\begin{equation}
\Delta \Phi - 3{\cal H}(\Phi'+{\cal H}\Phi) = 4\pi Ga^2\overline{\delta\varepsilon},
\label{Ein}
\end{equation}
\begin{equation}
(a\Phi)'_{,\mu} = 4\pi G a^2(\varepsilon_0+p_0)\overline{\delta u_{\mu}},
\label{Ein1}
\end{equation}
\begin{equation}
\Phi''+3{\cal H}\Phi'+(2{\cal H}'+{\cal H}^2)\Phi = 4\pi Ga^2\overline{\delta p}.
\label{Ein2}
\end{equation}
Here 
\begin{equation}
{\cal H} = \frac{a'}{a}.
\label{H}
\end{equation}
The primes here mean derivative with respect to the conformal time. Remark that for a radiative fluid, $w = 1/3$ and, with (\ref{barotrop}), $N = a$ and the conformal time emerges naturally from the ansatz for the lapse function. A remark is important here.
Equation (\ref{Ein1}) is identified with the usual $0-0$ component of the Einstein equation, which is absent in the Generalized Unimodular framework due to the constraint on the lapse function, but it emerges by considering the Bianchi's identities leading to the same usual form as in GR.

In the case of the radiation
\begin{equation}
a \sim \eta
\end{equation}
and 
\begin{equation}
{\cal H} = \frac{1}{\eta}.
\end{equation}
Combining Eqs. \eqref{Ein} and \eqref{Ein2}, we obtain the following equation
\begin{equation}
\Phi''+4{\cal H}\Phi'-\frac13\Delta\Phi=0.
\label{Ein3}
\end{equation}
For the Fourier plane-wave harmonics
\begin{equation}
\Phi = \Phi_{\vec{k}}e^{i\vec{k}\cdot\vec{x}},
\label{Fourier}
\end{equation}
The perturbative equation is:
\begin{equation}
\Phi_{\vec{k}}''+4H\Phi_{\vec{k}}'+\frac13k^2\Phi_{\vec{k}}=0.
\label{Ein4}
\end{equation}

Its general solution is 
\begin{equation}
\Phi_{\vec{k}} = \frac{1}{x^2}\left[C_1\left(\frac{\sin x}{x}-\cos x\right)+C_2\left(\frac{\cos x}{x}+\sin x\right)\right],
\label{Ein5}
\end{equation}
where 
\begin{equation}
x \equiv \frac{k\eta}{\sqrt{3}}.
\label{x}
\end{equation}

All metric functions can be determined explicitly. 
We have the relation,
\begin{equation}
(a\Phi)'_{,i} = 4\pi G a^3(\varepsilon_0+p_0)E'_{,i}.
\label{Ein6}
\end{equation}
 Then, we obtain
 \begin{equation}
 E' = C_0a(a\Phi)' + f(\eta),
 \label{Ein7}
 \end{equation}
 where 
 $C_0$ is a constant depending on the global quantity of the effective radiation in the universe, and $f(\eta)$ is a function which does not depend on spatial coordinates.
 Then,
 \begin{equation}
 E = C_0\int d\eta a(a\Phi)' + F(\eta).
 \label{Ein8}
 \end{equation}
 
 For the function $\phi$, we find:
 \begin{equation}
 \phi = \Phi -\frac{1}{a}[a(C_0a(a\Phi)'+f]'.
 \label{phi-new}
 \end{equation}
Analogously, 
 \begin{equation}
 \psi = \Phi +\frac{a'}{a}(C_0a(a\Phi)'+f).
 \label{psi-new}
 \end{equation}
 We obtain the following consistency condition:
 \begin{equation}
 2\Phi-C_0(a(a\Phi)')'-f'+\frac{C_0}{3}\int d\eta a(a\Delta\Phi)'=0.
 \label{consist}
 \end{equation}

Using the background solutions for a radiative fluid we find:
\begin{equation}
E'_{,i} = \frac12\eta(\eta\Phi)'_{,i},
\label{eta}
\end{equation}
\begin{equation}
E'=\frac12\eta(\eta\Phi)'+f(\eta),
\label{eta1}
\end{equation}
\begin{equation}
E =\frac12 \int d\eta \eta(\eta\Phi)'+F(\eta).
\label{eta2}
\end{equation}
\begin{equation}
\phi = \Phi -\frac{1}{\eta}\left[\eta\left(\frac12\eta(\eta\Phi)'+f\right)\right]',
\label{eta3}
\end{equation}
\begin{equation}
\psi = \Phi+\frac{1}{\eta}\left(\frac12\eta(\eta\Phi)'+f\right),
\label{eta4}
\end{equation}
\begin{equation}
2\Phi-\left(\frac12\eta(\eta\Phi)'+f\right)'+\frac16\int d\eta\eta(\eta\Delta \Phi)' = 0.
\label{consist1}
\end{equation}

All the solutions arising in the General Relativity in terms of gauge-invariant potentials are valid also for the generalized unimodular gravity, but their interpretation is different because we cannot connect the gauge-invariant potentials with the Newtonian potential since we cannot introduce the conformal-Newtonian gauge.

\section{Conclusion}

The usual unimodular condition, for which the determinant of the metric is fixed as a constant, can be generalized by considering the lapse function $N$ as a function of the determinant of the spatial part of the metric $\gamma$.
 In the cosmological context, this implies to obtain a description for the dark sector (dark matter and dark energy) of the universe in terms of geometric quantities. In the context of the present analysis, the effective equation of state of this {\it geometric} dark fluid is restricted to a linear relation between the effective matter and pressure. 
 
The usual expressions for the background universe can be re-obtained but in a pure geometric setting, at least for a single fluid case. Remark that the evolution of the universe can be approximated by a sequence of phases each one dominated by a given fluid.

A perturbative analysis has also been made using this generalized unimodular theory. 
Employing the gauge invariant formalism, the usual results obtained with the GR theory are recovered. However, due to the constraint imposed on the lapse function, some new relations appear on the perturbed metric variables.  
In particular, the longitudinal newtonian gauge can not be used. 
This means that, even if the results are the same as in GR, their interpretation may differ. 
To clarify this interpretation issue it is necessary a more complete analysis related to the cosmological observables and an extension of the model developed here to a more realistic scenario, mainly by including the ordinary matter content.

\bigskip

\noindent

{\bf Acknowledgements:} J.C.F. thanks CNPq (Brazil) and FAPES (Brazil) for partial financial support.


\end{document}